\documentclass[aps,prd,reprint,superscriptaddress,nofootinbib,floatfix,longbibliography]{revtex4-2}
\usepackage{amsmath,amssymb,bm,graphicx}
\newcommand{\thetak}{\theta_{\kappa}}

\newcommand{\bvec}{\boldsymbol{b}}
\newcommand{\dd}{\mathrm{d}}
\newcommand{\ii}{\mathrm{i}}

\usepackage[colorlinks=true,linkcolor=blue,citecolor=blue,urlcolor=blue]{hyperref}
\newcommand{\K}{\mathbf K}
\newcommand{\vk}{\mathbf k}
\newcommand{\vp}{\mathbf p}
\newcommand{\Awr}{A_{\rm PW}}
\newcommand{\B}{\mathcal B}
\newcommand{\LL}{\mathcal L}
\newcommand{\Iprep}{\mathrm{I}}
\newcommand{\II}{\mathrm{HH}}
\newcommand{\III}{\mathrm{CC}}
\newcommand{\nab}{\boldsymbol{\nabla}_{b}}
\newcommand{\sg}{\boldsymbol{\sigma}}
\newcommand{\across}[2]{[#1\times #2]_z}
\newcommand{\graph}[1]{\includegraphics[width=\linewidth]{figures/#1.pdf}}
\hypersetup{pdfauthor={Xue Gong and Ji-Yuan Liu},pdftitle={Transverse recoil and parity violation in twisted Møller scattering}}
\begin{document}
\title{Transverse recoil and parity violation in twisted M{\o}ller scattering}
\author{Xue Gong}
\email{xuegong@email.tjut.edu.cn}
\author{Ji-Yuan Liu}
\email{liujy@tjut.edu.cn}
\affiliation{Tianjin Key Laboratory of Quantum Optics and Intelligent Photonics, School of Physical Science and Technology, Tianjin University of Technology, Tianjin 300384, China}
\begin{abstract}
The parity-violating rate in M{\o}ller scattering of electron wave packets depends on how spin states at different incident momenta are superposed. We calculate the difference between mirror-related coincidence rates at tree level, summing over the final spins. Mixtures of helicity branches and of canonical spin branches can have identical spin populations at every momentum and the same distribution of axial angular momentum. Their relative spin rotations across the packet give different interference weights to the two chiralities. For a packet with unit winding incident on a zero-winding Gaussian packet, this difference is visible in the total transverse momentum of the outgoing pair. With helicity fixed within each vortex branch and canonical spin fixed within each Gaussian branch, the weak contributions from small and large recoils have opposite signs even for coaxial beams. At 100~MeV per beam and transverse amplitude widths of 0.8 and 1.0~MeV, the integrated signal reverses at a recoil cut of 1.209~MeV, close to the paraxial prediction of 1.206~MeV. Interchanging the spin preparations removes the reversal. For like preparations at balanced energies the leading weak difference is proportional to the curl, in beam displacement, of a weighted electromagnetic recoil moment. The coefficient doubles on changing both beams from helicity to canonical spin. A longitudinal momentum imbalance lifts a cancellation between the two canonical spin rotations and can reverse the weak signal at small recoil.
\end{abstract}
\maketitle

\section{Introduction}
In polarized M{\o}ller scattering, reversing the longitudinal polarization of one electron beam against an unpolarized target selects the interference of photon exchange with the vector--axial part of the weak neutral current~\cite{Derman,CzarneckiSpin}. The small electron weak charge, proportional at tree level to $1-4\sin^2\theta_W$, makes this asymmetry sensitive to the weak mixing angle. E158 measured the asymmetry at low momentum transfer~\cite{Anthony,L161}, and the MOLLER experiment aims to improve the precision~\cite{L163,Kumar}. The interpretation of such measurements requires radiative corrections~\cite{Czarnecki}, including two-loop contributions from closed fermion loops~\cite{Du} and bosonic diagrams~\cite{Chen}. Recent analyses address the low-energy effective theory and the organization of the two-loop expansion~\cite{L160,L162}.

For independent plane waves with equally populated spin states on each beam, the parity-odd contributions cancel at each scattering angle when the final spins are summed. An incoherent spread of beam momenta preserves this cancellation. A collision of localized electrons admits a different spin average. The two measured tracks fix the total incoming four-momentum, leaving several incident directions that can produce the same event. In the interference between two such directions the spin sum involves a spinor at one momentum and its conjugate at another. The relative spin rotation between them can affect the weak rate even when neither beam has a spin preference at any momentum.

Electron wave packets with a phase vortex carry an azimuthal current~\cite{Bliokh07} and provide a controllable phase between incident directions. Phase plates and holographic gratings have produced vortex electrons in microscopes~\cite{Uchida,Verbeeck,McMorran}. Orbital mode analysis~\cite{Guzzinati} and tunable phase plates~\cite{Tavabi} allow the incident winding to be measured and varied. At relativistic energies a proposed radio-frequency photoinjector uses a structured ultraviolet drive pulse~\cite{Dyatlov}. The optical mode has been generated and the electron transport through the gun and solenoids simulated~\cite{DyatlovLinac}.

Specifying the orbital mode alone leaves open the spin structure of the incident packet. Even in free space a Dirac mode of definite axial angular momentum can contain neighboring orbital harmonics~\cite{L199,L02,Guo}. External fields act on the orbital and spin angular momenta during transport~\cite{Silenko,Accel}. The spin distribution can change in a longitudinal magnetic field~\cite{Kruining} and at the fringe of a solenoid~\cite{Fringe}. Proposed spin filters exploit this coupling~\cite{Karimi,Grillo}. For scattering, the relevant preparation is the state at the interaction point.

The simplest collision in which the incident phases can be followed explicitly is that of two Bessel states~\cite{Vortex05,Vortex34,L08}. At a generic allowed transverse recoil two pairs of incident momenta contribute. Their interference in elastic electron scattering probes the difference of the Coulomb phases at the two momentum transfers~\cite{L131}. Averaging the helicities at fixed total angular momentum projection gives the two helicities different interference weights. Ivanov \emph{et al.} used this effect to analyze parity mixing in resonance production and the polarization of a produced vector meson~\cite{L31,L07}. Fixing the dominant orbital harmonic changes those weights~\cite{L131,L07}. Related spin effects occur in scattering of twisted neutrons by localized nuclei~\cite{L124} and in neutron propagation through a weak potential~\cite{L164}. In lepton annihilation and photon fusion the interference can select the outgoing spin state~\cite{L145,LPhoton}. Here both outgoing spins are unobserved. We also keep the distribution of total angular momentum projections fixed when comparing spin preparations on each beam.

Giving the incident states a spread in transverse momentum changes the interference fringes even for coaxial beams~\cite{Vortex130}. A relative displacement further changes the phase of each incident pair. Wave-packet formulations of twisted scattering~\cite{Vortex06,VortexErr} and of collisions at finite impact parameter~\cite{PhaseEPL,L12,L35} relate translations of the beams to phases in the momentum integral. The phase gradient near an optical vortex can give a large local momentum transfer~\cite{Berry,OpticalKick}. In a two-particle collision this effect, known as the superkick, appears as a tangential shift of the total transverse momentum of the final state~\cite{L196}. Li \emph{et al.} proposed its use in detecting high-energy vortices and discussed the choice of angular momentum held fixed in the spin average~\cite{L197}. Liu \emph{et al.} calculated the recoil in M{\o}ller scattering with a displaced probe, including the effects of imperfect alignment and position fluctuations~\cite{L16}. For Laguerre--Gaussian packets a smooth hard amplitude can often be evaluated at the mean incident momenta when calculating the event distribution~\cite{L17}.

For an electromagnetic coincidence rate the leading collinear approximation gives the same packet overlap for several spin preparations. In the parity-odd rate that term cancels, making the first spin-dependent angular corrections essential. We retain them in the interference of photon and neutral weak exchange and compare reflected configurations of the entire collision. The resulting weak count difference depends on which spin state is followed coherently across each beam. For like preparations a displacement scan relates this difference to the electromagnetic recoil distribution. For unlike preparations the upper limit on the accepted recoil can determine the weak sign even with the beams centered. Resolving the longitudinal momentum of the pair tests the energy dependence of the same spin rotations.

Section~\ref{states} introduces the spin preparations and derives the parity-odd interference between two incident momentum paths. Section~\ref{recoil} relates the weak response of finite wave packets to transverse recoil and examines the effect of longitudinal momentum selection. Section~\ref{spread} addresses spatial averaging and statistical sensitivity. Section~V summarizes the results.

\section{Incident spin states and the weak M{\o}ller amplitude}\label{states}
We label the two incident modes of $e^-(p_1)e^-(p_2)\to e^-(p_3)e^-(p_4)$ by the signs $\xi_1=+1$ and $\xi_2=-1$ of their longitudinal momenta. The axes of the beams are parallel to the laboratory $z$ axis, with beam 1 displaced from beam 2 by $\bvec$ in the transverse plane. All angular momentum projections refer to $+z$. For each event the two tracks determine $P=p_3+p_4$, the recoil $\K=\vp_{3\perp}+\vp_{4\perp}$, and the direction $\hat{\mathbf n}^*$ of electron 3, at polar angle $\theta^*$, after a rotationless boost to the rest frame of $P$. Exchanging the tracks reverses $\hat{\mathbf n}^*$.

To isolate parity violation we compare a setting denoted by $+$ with its reflection under $R_y:(x,y,z)\mapsto(x,-y,z)$. The reflected setting $-$ includes the reflected displacement, incident states and final momentum acceptance $\B$. Polar vectors transform by $R_y$, axial vectors by $-R_y$. The helicities and axial angular momentum projections reverse. Since $R_y$ is parity followed by a rotation, all parity-conserving contributions cancel in the difference of the two rates. An azimuthal asymmetry within one setting can have an electromagnetic origin, as in the Coulomb phase measurement proposed in Ref.~\cite{L131} or the transverse single-spin asymmetry from rescattering~\cite{Dixon,DixonErr}. Displaced targets can also produce angular asymmetries through the phases of an incident electron packet without vortex winding~\cite{Ultra}.

\begin{figure}[t]
\graph{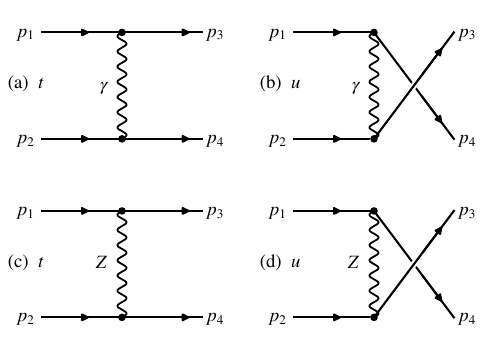}
\caption{Direct and exchanged final electrons in the photon (a,b) and neutral weak (c,d) graphs. Arrows follow electron number. The exchanged graphs enter with a relative minus sign.}\label{diagrams}
\end{figure}
With $s=P^2$, $t=(p_1-p_3)^2$ and $u_{\rm M}=(p_1-p_4)^2$, the amplitudes of Fig.~\ref{diagrams} at $|t|,|u_{\rm M}|\ll m_Z^2$ are
\begin{align}
 M_\gamma&=e^2\left(\frac{j_{31}\cdot j_{42}}{t}
                   -\frac{j_{41}\cdot j_{32}}{u_{\rm M}}\right),\nonumber\\
 M_Z&=-\sqrt{2}G_F(J_{31}\cdot J_{42}-J_{41}\cdot J_{32}).
 \label{graphs}
\end{align}
Here $j_{ij}^\mu=\bar u_i\gamma^\mu u_j$ and $J_{ij}^\mu=\bar u_i\gamma^\mu(g_V-g_A\gamma^5)u_j$, with $g_V=-1/2+2\sin^2\theta_W$ and $g_A=-1/2$. We retain the interference to first order in $G_F$ and use $e^2=4\pi\alpha$, $\alpha^{-1}=137.035999$, $\sin^2\theta_W=0.23122$, $G_F=1.1663787\times10^{-5}\ {\rm GeV}^{-2}$ and $m_e=0.510999$ MeV. At our beam energy $E=100$ MeV the relative propagator correction is at most of order $s/m_Z^2$.

Denote the coherent amplitudes for a specified spin branch and final momenta by $\mathcal A_\gamma$ and $\mathcal A_Z$. Angle brackets denote the sum over final spins and the classical average over incident branches. At mirror-related points define
\begin{align}
 Q_\pm&=\langle|\mathcal A_\gamma|^2\rangle_\pm,\quad
 W_\pm=2\operatorname{Re}\langle\mathcal A_\gamma^*\mathcal A_Z\rangle_\pm,\nonumber\\
 Q&=\tfrac12(Q_++Q_-),\ D=\tfrac12(W_+-W_-),\ A=D/Q.
 \label{counts}
\end{align}
The reflection selects the vector--axial interference in $D$. To first order in $G_F$, $A$ is the difference of the two rates divided by their sum. The photon contribution $D_{\rm em}=(Q_+-Q_-)/2$ provides a null test of the reflection. For comparison the ultrarelativistic plane-wave asymmetry, defined as left minus right for beam 1 with an unpolarized beam 2, is~\cite{CzarneckiSpin,L160}
\begin{equation}
 \Awr(s,y)=\frac{G_Fs(1-4\sin^2\theta_W)}{\sqrt{2}\pi\alpha}
 \frac{y(1-y)}{1+y^4+(1-y)^4} .
 \label{pw}
\end{equation}
At $y=-t/s=1/2$ and $s=4E^2$ it is $2.4022\times10^{-7}$. The sign of $A$ below refers to the incident windings specified for the $+$ setting.

A spin preparation specifies the two branches of the incident statistical mixture and the relative phases within each branch. In laboratory polar coordinates $(\theta,\phi)$ we take the helicity columns $w_h$ for $h=\pm1/2$ to be
\begin{equation}
 (w_+,w_-)=
 \begin{pmatrix}e^{-\ii\phi/2}&0\\0&e^{\ii\phi/2}\end{pmatrix}
 \begin{pmatrix}C_\theta&-S_\theta\\ S_\theta&C_\theta\end{pmatrix}.
 \label{spin}
\end{equation}
Here $C_\theta=\cos(\theta/2)$ and $S_\theta=\sin(\theta/2)$. A Pauli column $w$ defines the upper and lower components of a positive-energy spinor as $\sqrt{E_p+m_e}\,w$ and $(\sg\cdot\vp)w/\sqrt{E_p+m_e}$. Including the azimuthal factor, the incident columns on beam $a$ are chosen from
\begin{align}
 \Iprep:\ & e^{\ii m_{a,z}\phi}w_h(\vp),\qquad
 (m_{1,z},m_{2,z})=(1/2,-1/2),\nonumber\\
 \mathrm H:\ & e^{\ii(\ell_a+\xi_a h)\phi}w_h(\vp),\qquad
 (\ell_1,\ell_2)=(1,0),\nonumber\\
 \mathrm C:\ & e^{\ii\ell_a\phi}\chi_{s_z},\qquad
 \sigma_z\chi_{s_z}=2s_z\chi_{s_z} .
 \label{modes}
\end{align}
Each beam is an incoherent mixture of two individually normalized branches with equal weights. In H the phase $\exp(\ii\xi_a h\phi)$ removes the azimuthal phase of the dominant Pauli component of $w_h$ near the beam axis. The remaining scalar factor $e^{\ii\ell_a\phi}$ then gives the leading orbital harmonic for either helicity. The smaller component carries a neighboring harmonic. In C the two Pauli columns are fixed along the laboratory axis~\cite{MeanAxis}. The lower Dirac components still acquire neighboring harmonics through $\sg\cdot\vp$~\cite{L199,BliokhSpin}. In both cases $\ell_a$ labels the scalar winding, and the two branches have projections $J_z=\ell_a\pm1/2$ about the respective beam axes.

The order of letters in HH, HC, CH and CC follows the beam order. We use $(\ell_1,\ell_2)=(1,0)$ unless specified otherwise. This choice places the winding on just one beam. The second beam has a finite angular spread and supplies a coherent range of momenta even for $\ell_2=0$. Switching from HH to CC changes the spinors across both angular spectra. The two mixed cases separate the contributions of the individual beams.

For comparison, I fixes a single total projection on each beam. Its leading orbital harmonics have windings $m_{a,z}-\xi_a h$. The positive-helicity branches both have zero leading winding, whereas the negative-helicity branches have windings $+1$ and $-1$ on beams 1 and 2.

Let $U_a(\vp)$ contain the two columns in a canonical basis. For a common envelope $f_a$ the density matrix of one incident electron has kernel
\begin{equation}
 \rho_a(\vp,\vp')=\tfrac12 f_a(\vp) f_a^*(\vp')
 U_a(\vp)U_a^\dagger(\vp') .
 \label{rho}
\end{equation}
At fixed longitudinal momentum, transverse radius and $J_z$, free cylindrical Dirac modes span a two-dimensional spin space~\cite{Cylinder}. H and C each populate one coherent branch in each of two $J_z$ sectors. Equal weights for these sectors therefore need not give the same state. The product of spin matrices at $\vp=\vp'$ equals the identity. At unequal momenta C gives a scalar phase times the identity, whereas H includes the relative rotation of two helicity frames~\cite{Polyzou}. This difference is physical because the same branch label is superposed coherently over the packet. A basis rotation accompanied by the inverse rotation of the coefficients leaves Eq.~\eqref{rho} unchanged. Throughout, an unpolarized momentum distribution means that the diagonal blocks of this kernel have equal spin populations and zero spin vector. A measurement restricted to a spatial region can still select a polarized subensemble.

\begin{figure*}[t]
\graph{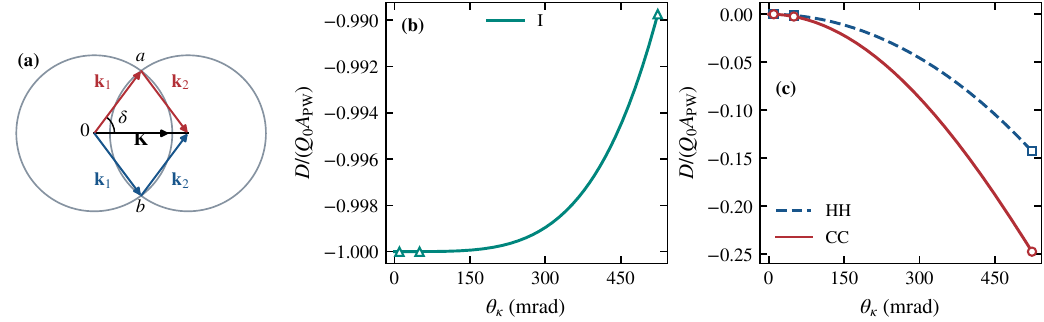}
\caption{Two incident paths and the response to their interference. (a) The two constructions of $\K=\vk_1+\vk_2$ in the transverse plane. The circles are centered at $0$ and $\K$. The paths are interchanged by reflection in the horizontal axis. (b,c) Signed weak half-difference in units of the incoherent intensity $Q_0$ times the plane-wave asymmetry, for $\delta=45^\circ$, $\bvec=0$ and $\hat{\mathbf n}^*=\hat{\mathbf x}$. Curves use Eq.~\eqref{factors} and symbols the massless spin amplitudes. The vertical scales differ.}\label{paths}
\end{figure*}
The dependence of $D$ on the off-diagonal blocks is simplest for massless electrons. A line of chirality $\eta$ ($+1$ for right, $-1$ for left) has coupling $g_\eta=g_V-\eta g_A$. Opposite chiralities contribute the parity-even product $g_V^2-g_A^2$. For equal chiralities the term $-2\eta g_Vg_A$ in $g_\eta^2$ changes sign. In this channel the contraction of two Weyl currents gives
\begin{equation}
 2\,\det(w_3,w_4)^*\,\det(w_1,w_2)
 \label{det}
\end{equation}
up to spinor normalization factors. Exchange reverses the outgoing determinant. The two photon graphs therefore add with the factor $1/t+1/u_{\rm M}$ and the two contact contributions add with equal weights. For a single incident pair of momenta the determinant has the same modulus for either chirality. For two different pairs, the product of one determinant with the complex conjugate of the other has opposite imaginary parts for the two chiralities. Multiplication by the relative orbital phase converts this difference into a real interference term already at tree level.

Consider the two intersections of equal transverse momentum rings in the two-path construction of Ref.~\cite{L131}, shown in Fig.~\ref{paths}(a). Set
\begin{equation}
 (X,Y,Z)=(\sin\thetak\cos\delta,\sin\thetak\sin\delta,\cos\thetak).
\end{equation}
For separated roots ($0<\delta<\pi/2$) the incoming directions are $(X,\pm Y,Z)$ and $(X,\mp Y,-Z)$, with upper signs for path $a$. The two amplitudes have weight $1/\sqrt{2}$ after removal of their common geometric factor. Write $Q_j$ and $A_j=\Awr(s,-t_j/s)$ for the unpolarized electromagnetic intensity and polarized analyzer on path $j=a,b$. Then $Q_0=(Q_a+Q_b)/2$ is the incoherent reference. For H and C the scalar phases of the two roots differ by $2(\ell_1-\ell_2)\delta$ at zero displacement. A common shift in the two windings adds only a common phase since $\phi_1+\phi_2=2\phi_K$ modulo $2\pi$ on both roots. For the labels of Eq.~\eqref{modes} the relative scalar phase is $\Phi=2\delta-2|\vp_1|Y b_y$, with translation phase $e^{-\ii\vp_{1\perp}\cdot\bvec}$. The massless result is
\begin{align}
 D_i&=-G_i\sin\Phi\,\frac{Q_a A_a+Q_b A_b}{2},\nonumber\\
 G_{\Iprep}&=\frac{Z\sin2\delta}{1-X^2},\nonumber\\
 G_{\II}&=\frac{XY}{1-X^2}
 \left(1-\tan^2\frac{\thetak}{2}\cos2\delta\right),\nonumber\\
 G_{\III}&=\frac{2XYZ}{1-X^2}.
 \label{factors}
\end{align}
The contact term is independent of the root apart from its spinor factor. Its interference with photon exchange therefore samples the sum of the two photon factors even for oblique emission. Equation~\eqref{factors} gives a signed numerator. The asymmetry also depends on the interference in $Q_i$, particularly near destructive interference.

For I the right-handed determinant at root $a$ is proportional to $Z\cos\delta-\ii\sin\delta$. At small $\thetak$ its phase cancels the winding phase to leading order. For left chirality the phases add, giving destructive interference between the two paths at $\delta=45^\circ$. This helicity selection accounts for the large response in Fig.~\ref{paths}(b) and shares its origin with the fixed-projection spin effects of Refs.~\cite{L31,L07}.

With the compensated phases of HH the first imaginary term in the determinant comes from the product of two small spinor components. For CC the projections onto the chiral spinors at the two momenta supply further phases of the same order. Expanding Eq.~\eqref{factors} gives $G_{\II}\simeq\thetak^2\sin(2\delta)/2$ and $G_{\III}\simeq\thetak^2\sin(2\delta)$. At 50 mrad, $\delta=45^\circ$ and the outgoing direction of Fig.~\ref{paths}(c), the two values of $D/(Q_0\Awr)$ are $-0.001251$ and $-0.002498$. Removing the path cross terms makes $D$ vanish for each of the three mixtures.

\section{Transverse recoil and parity-violating response}\label{recoil}
In a finite beam the same final state receives contributions from a continuum of incident momentum pairs. Their relative phases vary with the transverse separation of the beams. To calculate both the recoil and the accepted probability we use a normalized envelope for each branch $r$,
\begin{align}
 f_{ar}(\vp)&=N_{ar}
 \left(\frac{\kappa}{\sigma_a}\right)^{d_{ar}}
 e^{-\kappa^2/(2\sigma_a^2)-(p_z-\xi_a p_0)^2/(2\sigma_z^2)}
 F_a,\nonumber\\
 1&=\int\dd\Pi_p\, |f_{ar}|^2,\qquad
 \dd\Pi_p=\frac{\dd^3p}{(2\pi)^3 2E_p},
 \label{packet}
\end{align}
where $\kappa=|\vp_\perp|$, $p_0=\sqrt{E^2-m_e^2}$ and $F_a$ tapers the remote tails (Appendix~\ref{numerics}). The amplitude widths are $(\sigma_1,\sigma_2,\sigma_z)=(0.8,1.0,2.0)$ MeV. The powers $(d_1,d_2)=(1,0)$ give a radial-index-zero Laguerre--Gaussian envelope with unit winding on beam 1 and a Gaussian on beam 2 for the H and C preparations. The Gaussian provides a localized probe of the transverse phase of beam 1. Its width determines which incident momenta can combine coherently at fixed recoil. We also use these powers for I with common spectra. A second realization of I, labeled natural, takes $d_{ah}=|m_{a,z}-\xi_a h|$. The latter choice makes each leading harmonic regular at the axis but gives a longitudinal polarization $(|f_{a+}|^2-|f_{a-}|^2)/(|f_{a+}|^2+|f_{a-}|^2)$ conditional on momentum.

\begin{figure*}[t]
\graph{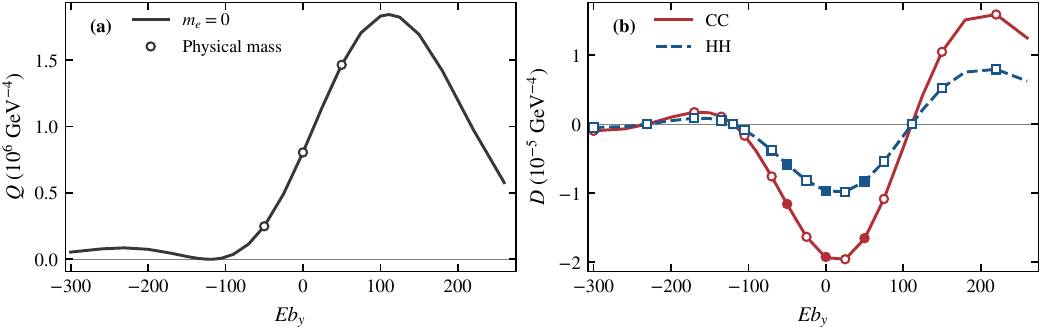}
\caption{Dependence on the displacement along $y$ at $P^0=2E$, $P_z=0$, $\K=(1.2,0)$ MeV and $\hat{\mathbf n}^*=\hat{\mathbf x}$. (a) Electromagnetic density for CC. HH agrees on this scale. (b) Weak density computed with massless electrons (lines) and with the physical mass (filled symbols). Open symbols use the derivative of the massless photon density in Eq.~\eqref{grad}.}\label{local}
\end{figure*}
At fixed outgoing momenta, write $\vk=\vp_{1\perp}$, $\vp_{2\perp}=\K-\vk$ and suppress spin labels. For $X=\gamma,Z$ we use
\begin{align}
 \mathcal A_X(\bvec)&=\int\dd\nu_P\,f_1 f_2\,e^{-\ii\vk\cdot\bvec}M_X,\nonumber\\
 \dd\nu_P&=\dd\Pi_1\dd\Pi_2(2\pi)^4\delta^4(P-p_1-p_2).
 \label{conv}
\end{align}
Here $M_X$ includes the azimuthal factors of Eq.~\eqref{modes}. The disjoint supports distinguish the two incident modes, and the relative minus sign in Eq.~\eqref{graphs} implements Fermi statistics. The densities $Q$ and $D$ now have dimension (energy)$^{-4}$. Integration over distinct final momenta gives the dimensionless probability and weak half-difference per incident pair,
\begin{align}
 (Q_{\B},D_{\B})&=\int_{\B}(Q,D)\,\dd\Gamma,\qquad A_{\B}=D_{\B}/Q_{\B},\nonumber\\
 \dd\Gamma&=\frac{\dd\Pi_3\dd\Pi_4}{2!}
 =\frac{\dd^4P}{(2\pi)^4}\frac{\beta\,\dd\Omega^*}{64\pi^2},
 \label{measure}
\end{align}
with $\beta=\sqrt{1-4m_e^2/s}$. The angular domain includes both representatives of an unordered pair.

\subsection{Displacement dependence of the recoil distribution}

For hard scattering well away from the photon poles, the leading spin-independent packet integral multiplies each collinear helicity amplitude~\cite{L17}. The parity-odd density requires the first imaginary part of the chiral overlap. Consider two terms of Eq.~\eqref{conv} with transverse momenta $\vk$ in the amplitude and $\vk'$ in its conjugate. After factoring out the orbital phases, write the overlap as a real factor times $1-\ii\eta g_i$. At $P_z=0$, $P^0=2E$, the leading term in the opening angles for the two joint preparations is
\begin{equation}
 g_i=\frac{C_i}{E^2}\across{\K}{(\vk-\vk')},\qquad
 C_{\II}=\tfrac14,\quad C_{\III}=\tfrac12 .
 \label{phase}
\end{equation}
The two roots of Sec.~\ref{states} give $\across{\K}{(\vk-\vk')}=4E^2XY$ at zero mass. Equation~\eqref{phase} extends their leading angular dependence to arbitrary pairs of paraxial components at balanced energies (Appendix~\ref{spinapp}).

In the left-minus-right combination the imaginary part enters with $+\ii g_i$. Differentiating the product of the translation factors in $Q_i$ inserts $-\ii(\vk-\vk')$. The leading spin-independent convolution is common to the photon amplitudes, so their relative helicity weights are accounted for by the plane-wave analyzer of Eq.~\eqref{pw}. With $y_0=(1-\hat n_z^*)/2$ this gives
\begin{equation}
 D_i\simeq-\Awr(s,y_0)\frac{C_i}{E^2}\across{\K}{\nab Q_i}.
 \label{grad}
\end{equation}
To test this ultrarelativistic expansion we insert the full photon density in Eq.~\eqref{grad} and compare the result with a direct calculation of the photon--$Z$ interference. The coefficient $C_i$ must be supplied by the spin preparation. It cannot be deduced from the leading electromagnetic distribution, which is common to HH and CC.

\begin{figure*}[t]
\centering\includegraphics[width=.88\linewidth]{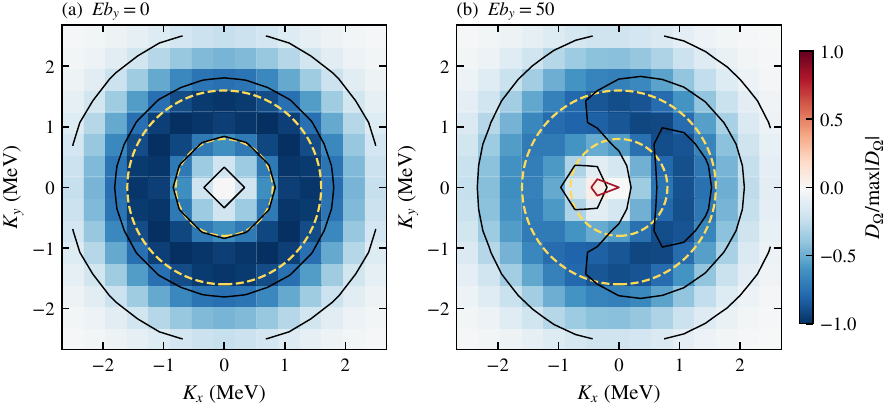}
\caption{Recoil plane for CC at fixed $P^0=2E$ and $P_z=0$, integrated over the $60^\circ$--$120^\circ$ center-of-mass band. Color gives the signed angular integral $D_\Omega$ in units of the largest absolute value across both panels. Black contours show the electromagnetic density at 10, 40 and 80\% of its common maximum where reached. The red line in (b) encloses the small positive region. Dashed circles bound the annulus A. Each cell shows a sample on the original $15\times15$ grid. Finite probabilities use separate integrals over all four components of $P$.}\label{map}
\end{figure*}
For the recoil along $+x$ in Fig.~\ref{local}, the slope of the rate with $b_y$ determines the weak sign. At the beam center CC gives $Q=8.056\times10^5\,{\rm GeV}^{-4}$ and $D=-1.925\times10^{-5}\,{\rm GeV}^{-4}$. The corresponding HH difference is $-9.676\times10^{-6}\,{\rm GeV}^{-4}$. Most of the departure from the factor of two follows from a term linear in $m_e/E$ for CC (Appendix~\ref{spinapp}).

\begin{table*}[t]
\caption{Centered collisions at $E=100$ MeV with physical electron mass. The first letter specifies the vortex and the second the Gaussian partner. I denotes the fixed-projection controls. The two recoil windows include $|P^0-2E|,|P_z|\leq2$ MeV, $60^\circ\leq\theta^*\leq120^\circ$ and both full azimuths. Entries are probabilities per incident pair, signed weak half-differences and asymmetries.}\label{rates}
\begin{ruledtabular}
\begin{tabular}{lccc ccc}
&\multicolumn{3}{c}{A: $0.8\leq K\leq1.6$ MeV}&\multicolumn{3}{c}{B: $0\leq K\leq2.4$ MeV}\\
\cline{2-4}\cline{5-7}
& $Q_{\B}$ & $D_{\B}$ & $A_{\B}$ & $Q_{\B}$ & $D_{\B}$ & $A_{\B}$\\
\hline
I common & $8.343\times10^{-10}$ & $-1.422\times10^{-16}$ & $-1.704\times10^{-7}$ & $1.945\times10^{-9}$ & $-2.543\times10^{-16}$ & $-1.307\times10^{-7}$ \\
I natural & $8.277\times10^{-10}$ & $-8.960\times10^{-17}$ & $-1.082\times10^{-7}$ & $1.846\times10^{-9}$ & $-1.570\times10^{-16}$ & $-8.505\times10^{-8}$ \\
HH & $4.448\times10^{-10}$ & $-4.528\times10^{-21}$ & $-1.018\times10^{-11}$ & $9.542\times10^{-10}$ & $-9.713\times10^{-21}$ & $-1.018\times10^{-11}$ \\
HC & $4.448\times10^{-10}$ & $-4.066\times10^{-21}$ & $-9.141\times10^{-12}$ & $9.543\times10^{-10}$ & $-8.939\times10^{-21}$ & $-9.368\times10^{-12}$ \\
CH & $4.448\times10^{-10}$ & $-9.471\times10^{-21}$ & $-2.129\times10^{-11}$ & $9.543\times10^{-10}$ & $-2.010\times10^{-20}$ & $-2.106\times10^{-11}$ \\
CC & $4.449\times10^{-10}$ & $-9.009\times10^{-21}$ & $-2.025\times10^{-11}$ & $9.543\times10^{-10}$ & $-1.933\times10^{-20}$ & $-2.025\times10^{-11}$ \\

\end{tabular}
\end{ruledtabular}
\end{table*}
The displacement dependence can be evaluated analytically when the longitudinal weights vary slowly over the transverse kinetic-energy spread $\sim\sigma_a^2/E$. Completing the square in the transverse integral gives a common scalar amplitude proportional to
\begin{equation}
 (\lambda\K-\ii \sigma_*^2\bvec)_+
 \exp\left[-\frac{K^2}{2(\sigma_1^2+\sigma_2^2)}
 -\frac{\sigma_*^2 b^2}{2}-\ii\lambda\K\cdot\bvec\right].
 \label{gauss}
\end{equation}
Here $K=|\K|$, $\sigma_*^{-2}=\sigma_1^{-2}+\sigma_2^{-2}$, $\lambda=\sigma_*^2/\sigma_2^2$ and $v_\pm=v_x\pm\ii v_y$. In Fig.~\ref{local} the prefactor is $\lambda K+\sigma_*^2 b_y$. It vanishes at $Eb_y=-120$. The full amplitude also samples the variation of the spinors and photon propagators across the packet. At this scalar zero the first angular correction to the amplitude gives a residual rate quadratic in the opening angle. For massless electrons $Q(b_y=-120/E)/Q(0)$ is $6.16\times10^{-5}$ for CC and $2.20\times10^{-5}$ for HH. Halving both transverse widths and $K$ at fixed $K/\sigma_2$, and following the node to $Eb_y=-240$, reduces both fractions by a factor of four.

On the positive side the prefactor grows until loss of spatial overlap dominates the rate. At $b=0$ and away from the vortex zero, Eq.~\eqref{grad} gives $A_{\III}/\Awr\simeq-\sigma_2^2/E^2$ and half this value for HH. The width of the Gaussian probe therefore sets the scale of the centered asymmetry. Interchanging the two transverse widths gives predictions of $-6.40\times10^{-5}$ and $-3.20\times10^{-5}$, respectively, compared with $-6.37\times10^{-5}$ and $-3.20\times10^{-5}$ at physical mass.

The continuous overlap also changes the winding dependence of the two-path result. At fixed $\K$, unequal radii allow $\phi_1+\phi_2$ to vary inside the integral. A common unit shift of the windings now inserts $e^{\ii(\phi_1+\phi_2)}$ under the integral, as in the corresponding comparison for photon fusion~\cite{LPhoton}. This geometrical effect occurs already in the scalar overlap of two twisted beams~\cite{Vortex130,L17}. To isolate its influence on the weak rate we keep the same radial powers $(d_1,d_2)=(2,1)$ in both states. At the kinematics of Fig.~\ref{local} with $b=0$ and $m_e=0$, the CC ratios $A/\Awr$ are $-2.389\times10^{-4}$ for $(1,0)$ and $-1.360\times10^{-4}$ for $(2,1)$. Only the latter has the radial powers of the corresponding lowest radial modes. The shared winding difference fixes the phase between ideal roots but leaves the relative phases across the finite overlap undetermined.

We integrate over an annulus A and a disk B with the cuts of Table~\ref{rates}. The slice at central energy and longitudinal momentum in Fig.~\ref{map} illustrates the effect of the recoil cuts. At zero displacement $D$ follows the ring of high electromagnetic density. A transverse offset shifts the ring and produces a region of positive $D$ on the side with low rate. At $Eb_y=50$ each quadrant of B still gives a negative integrated difference, with sum $-1.58\times10^{-20}$ for CC. The centered HH and CC asymmetries vary little as the cuts expand from A to B, in agreement with the cancellation of $K$ in the centered ratio. For I, admitting the small-$K$ region changes the relative weights of the helicities and appreciably reduces $|A_{\B}|$.

A directional acceptance separates the effect of the winding from that of the collision geometry. Consider a box in $(P^0,K_x,K_y,P_z)$ about $(2E,1.2~{\rm MeV},0,0)$ with half-widths $w_P(\sigma_z,\Sigma,\Sigma,\sigma_z)$, where $\Sigma^2=\sigma_1^2+\sigma_2^2$. We accept one of the two tracks within $10^\circ$ of $+x$ in the pair frame. With centered beams and CC, widening the box from $w_P=0.25$ to 3 raises the probability from $6.15\times10^{-14}$ to $5.59\times10^{-11}$, a factor of about 908. The asymmetry remains $-2.36\times10^{-11}$ to three significant figures. The increase in yield reflects the larger fraction of the recoil distribution sampled at nearly fixed analyzing power.

Now remove only $e^{\ii\phi_1}$ from the incident state, retaining the radial factor $\kappa_1/\sigma_1$. The resulting packet has zero winding and a radial zero, unlike a fundamental Gaussian. At $w_P=0.25$ and $b=0$ reflection in the $xz$ plane leaves the configuration invariant, so $D_{\B}=0$. With $Eb_y=\pm50$ the same box gives $A_{\B}=\pm7.63\times10^{-12}$. In this case the displacement and the selected recoil define a handed configuration. Integrating over the entire recoil azimuth with a full azimuthal band of exit directions restores reflection symmetry in the plane containing $\bvec$ and the beam axis. The geometric contribution cancels. A vortex retains a handedness under these cuts even at zero offset.

For HH and CC with cuts independent of displacement one can integrate Eq.~\eqref{grad} before differentiating. To leading order about equal beam energies the result is
\begin{align}
 \mathbf J_i(\bvec)&=\int_{\B}\Awr(s,y_0)\,\K Q_i\,\dd\Gamma,\nonumber\\
 D_{\B,i}&\simeq\frac{C_i}{E^2}(\nab\times\mathbf J_i)_z .
 \label{curl}
\end{align}
For balanced events spanning a range of energies, one can include the event weight $(2/P^0)^2$ inside the moment in place of the overall $E^{-2}$. The vector $\mathbf J_i$ is the first moment of the accepted electromagnetic distribution per incident pair. Its weight is calculable for an assumed weak coupling and is invariant under track exchange. A measurement could accumulate $\Awr\K$ at neighboring offsets after mapping the reflected events back to the plus coordinates and normalizing to incident pairs. Including the parity-even weak rate in this moment changes the prediction only at second order in $G_F$. The mean momentum per accepted collision used to characterize a superkick~\cite{L197,L16} would have to be multiplied by the acceptance probability before taking the derivative.

\begin{figure*}[t]
\graph{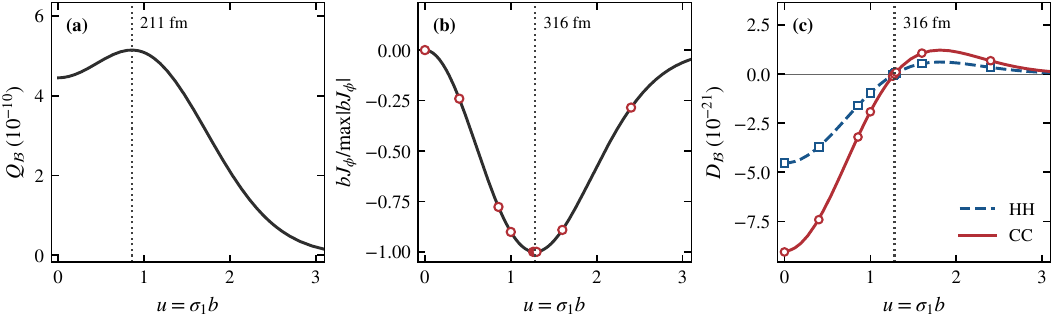}
\caption{Displacement scan in annulus A. (a) Electromagnetic probability for CC, maximal at 211~fm. (b) Weighted tangential moment times $b$ for CC, normalized to the largest sampled magnitude (circles), and the leading Gaussian prediction normalized at its extremum (line). (c) Direct weak differences (lines) and predictions from the electromagnetic moments (open symbols). The dotted lines in (b,c) mark the stationary circulation at 316~fm.}\label{zero}
\end{figure*}
For axially symmetric cuts the curl depends only on the tangential component \mbox{$J_\phi=\mathbf J\cdot(\hat{\mathbf z}\times\hat{\bvec})$},
\begin{equation}
 (\nab\times\mathbf J)_z=\frac{1}{b}\frac{\dd}{\dd b}(bJ_\phi).
 \label{radial}
\end{equation}
With these cuts a rotation by $\pi$ takes $\bvec$ to $-\bvec$ without changing the accepted rates. A reversal in the weak count thus requires a change in the separation $b$. At the origin $\mathbf J=0$ by symmetry and the curl tends to $2J_\phi'(0)$. The interference term in the square of Eq.~\eqref{gauss} is linear in $\across{\K}{\bvec}$. It integrates to zero in the rate but survives weighting by the tangential component of $\K$, giving $bJ_\phi\propto-b^2\exp(-\sigma_*^2 b^2)$. Its stationary point predicts a zero of the accepted weak difference at
\begin{equation}
 u_0=\sigma_1 b_0\simeq\sqrt{1+\sigma_1^2/\sigma_2^2}=1.281 .
 \label{node}
\end{equation}
For full azimuth the fixed radial cuts change the overall coefficient of this term. Its displacement dependence is the same as long as the longitudinal and transverse integrations factorize.

The azimuthally integrated rate retains the two squares in the prefactor. Write $R_{\B}^2$ for the mean of $K^2$ over the accepted radii with weight $K\exp[-K^2/(\sigma_1^2+\sigma_2^2)]\,\dd K$, excluding the vortex prefactor. Then
\begin{equation}
 Q_{\B}(b)\propto
 (\lambda^2 R_{\B}^2+\sigma_*^4 b^2)\exp(-\sigma_*^2 b^2).
 \label{profile}
\end{equation}
The rate peaks off axis if $b^2=\sigma_*^{-2}-R_{\B}^2/\sigma_2^4$ is positive. For A, $R_{\B}^2=1.417~\mathrm{MeV}^2$ gives $\sigma_1 b=0.856$ (211~fm). Increasing the accepted recoil can move the maximum to the origin.

Figure~\ref{zero} compares the two positions with the integrated interference. We differentiate the electromagnetic moment with step $\Delta u=0.005$ in $u=\sigma_1 b$. At the center the predictions for HH and CC are $-4.527$ and $-9.053$ in units of $10^{-21}$, compared with $-4.528$ and $-9.009$ from direct integration. At the rate maximum the predicted CC difference is still $-3.20\times10^{-21}$. It changes from $-1.10\times10^{-22}$ to $+9.84\times10^{-23}$ between $u=1.26$ and $1.30$. The zeros of both direct differences agree with the recoil prediction at $u\simeq1.281$ (316~fm). A separate cut $1.6<K<2.2$ MeV at $u=1.6$ gives a positive CC asymmetry of $5.26\times10^{-12}$.

\subsection{Spin preparation and recoil acceptance}

The factor of two in Eq.~\eqref{phase} includes a contribution from the beam with zero winding. To separate the two rotations we allow the incident energies to differ, writing $a=(P^0+P_z)/2$ and $c=(P^0-P_z)/2$ at leading order. Define the electromagnetic bilinears
\begin{align}
 T_i&=\across{\K}{\nab Q_i},\nonumber\\
 V_i&=\operatorname{Im}\langle
 (\partial_{b_x}\mathcal A_{\gamma,i})^*
  \partial_{b_y}\mathcal A_{\gamma,i}\rangle .
 \label{tv}
\end{align}
The index $i$ labels the pair of spin preparations. Let $n_j=1$ for C on beam $j$ and zero for H. Projection of the canonical columns onto the local chiral directions gives (Appendix~\ref{spinapp})
\begin{equation}
 \frac{D_i}{\Awr}\simeq -\frac{T_i}{4ac}
 - n_1\frac{V_i}{2a^2}
 + n_2\frac{2V_i-T_i}{4c^2}.
 \label{legs}
\end{equation}
The first term comes from the incoming determinant. The other two arise from the oriented areas spanned by the transverse momenta of each electron in the amplitude and its conjugate. The two areas enter with opposite signs because the electrons propagate near opposite axes. For beam 2 the origin of transverse momentum in the $\vk$ integral is shifted to $\K$, which also generates the extra $T_i$ term. At $a=c=E$ the two $V_i$ terms cancel for CC. For either mixed preparation a phase dependence remains even at equal energies.

The separate changes can be evaluated at the center directly from Eq.~\eqref{gauss}. Take $\K=K\hat{\mathbf x}$ by axial symmetry. After removing a common factor the amplitude and its $b_x,b_y$ derivatives are $\lambda K$, $-\ii(\sigma_*^2+\lambda^2 K^2)$ and $\sigma_*^2$, respectively. Thus $2V/T=\lambda+\sigma_2^2/K^2$. Integrating the two bilinears separately over the annulus or disk gives
\begin{gather}
 X_{\B}=\lambda+\sigma_2^2/R_{\B}^2,\nonumber\\
 (r_{\II},r_{\rm HC},r_{\rm CH},r_{\III})\simeq(1,2-X_{\B},1+X_{\B},2).
 \label{mixed}
\end{gather}
Here $r_i=D_{\B,i}/D_{\B,\II}$ and the weights are evaluated at balanced energies in the common scalar approximation. The sign of the change on switching the Gaussian partner depends on whether $X_{\B}$ exceeds unity. For A, $X_{\B}=1.096$. The partner therefore reduces the magnitude of the HH difference while the vortex increases it. This dependence on the radial cut originates in the finite phase response near $K=0$, where the intensity gradient term vanishes.

Table~\ref{rates} resolves both effects at physical mass. Relative to HH, changing only the vortex to C increases the magnitude of the annular asymmetry by a factor of 2.09, while changing only the partner to C reduces it by $10.2\%$. The electromagnetic probabilities for CH and HC agree to the precision shown, while $D_{\B,\rm CH}/D_{\B,\rm HC}=2.33$. Changing both beams gives a ratio of 1.99. The partial cancellation in this last comparison accounts for the larger signal in CH than in CC.

\begin{figure*}[t]
\graph{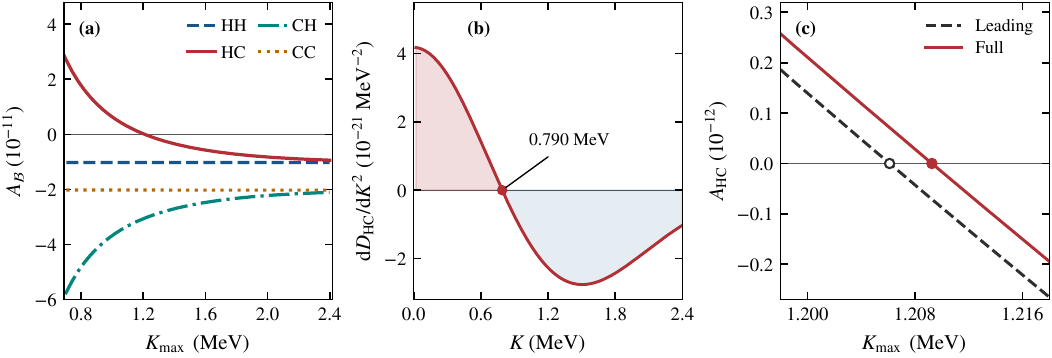}
\caption{Coaxial beams with the energy, longitudinal momentum and angular cuts of Table~\ref{rates}. (a) Integrated asymmetries for $0<K<K_{\max}$ at physical mass. (b) Contribution per unit $K^2$ to the HC weak half-difference. The change of sign at 0.790~MeV marks the maximum of the cumulative difference. (c) The HC disk asymmetry near its zero. The open and filled circles show the leading prediction and the zero of the direct photon--$Z$ interference, respectively.}\label{disk}
\end{figure*}

To leading order the change induced by switching the partner vanishes at $X_{\B}=1$. A second condition, $X_{\B}=2$, gives a zero of the \emph{total} HC difference. In this preparation the chiral determinant contributes $-T/(4E^2)$ to $D/\Awr$ and the canonical rotation on beam 2 contributes $(2V-T)/(4E^2)$. The sum is $(V-T)/(2E^2)$. For the reverse assignment CH the rotation on beam 1 contributes $-V/(2E^2)$, reinforcing the determinant at the center. The difference between the two assignments is largest at small recoil. There $T$ vanishes as $K^2$, while the two derivatives of the vortex amplitude remain finite and in quadrature. No displacement is required for this interference.

At $b=0$ the leading bilinears are proportional to $2\sigma_*^2\lambda K^2$ and $\sigma_*^2(\sigma_*^2+\lambda^2 K^2)$ for $T$ and $V$, with the same Gaussian weight. For the decoupled longitudinal and angular cuts of Table~\ref{rates}, the signed contribution from a thin ring is therefore
\begin{equation}
 \frac{\dd D_{\rm HC}}{\dd K^2}\ \propto\
 e^{-K^2/\Sigma^2}\big[\sigma_2^2-(2-\lambda)K^2\big].
 \label{shell}
\end{equation}
The proportionality factor is positive for the specified winding and weak couplings. Each ring inside $K_s=\sigma_2/\sqrt{2-\lambda}$ gives a positive contribution, and each outer ring gives a negative one. The ring result applies to the numerator even where the leading scalar approximation to $Q$ is small. Dividing by that approximation arbitrarily close to $K=0$ would give a spurious divergence.

For a disk, put $z=K_{\max}^2/\Sigma^2$. The mean $R_{\B}^2=\Sigma^2[1-z/(e^z-1)]$ increases from zero to $\Sigma^2$. Since $K_s^2/\Sigma^2=(1-\lambda)/(2-\lambda)$ lies strictly between these limits, $R_{\B}^2=K_s^2$ has a unique nonzero solution,
\begin{equation}
 e^z-1=(2-\lambda)z,\qquad z>0 .
 \label{crossing}
\end{equation}
As the disk widens, $X_{\B}\to 1$ in this approximation and $D_{\B,\rm HC}/D_{\B,\II}\to1$. The limiting difference is negative. An annulus with inner radius below $K_s$ also crosses once as its outer edge increases, since removing the positive inner disk makes the large-radius integral more negative. An annulus starting above $K_s$ collects only negative contributions. HH, CH and CC give negative differences for every disk of nonzero radius in this approximation.

Figure~\ref{disk} shows the full calculation. The HC ring changes sign at 0.790~MeV, close to the predicted 0.788~MeV. The negative outer contribution compensates the entire inner disk at $K_{\max}=1.2093$~MeV. Here $Q_{\B}=2.48\times10^{-10}$ per pair. The cancellation occurs between populated recoil intervals, far from the local amplitude minimum of Fig.~\ref{local}. Increasing $K_{\max}$ from 0.8 to 1.4~MeV changes $A_{\B,\rm HC}$ from $+1.77\times10^{-11}$ to $-3.42\times10^{-12}$. The two cuts can be applied to the same recorded events, with no change of the incident beams.

Equation~\eqref{crossing} predicts 1.2061~MeV. With $m_e=0$ the direct result is 1.2062~MeV, so the shift at physical mass comes mainly from the spinor mass dependence. Halving either the longitudinal half-width or the range in $\cos\theta^*$ changes the physical crossing by less than $0.1$~keV. The transverse widths have a larger effect. At fixed $\sigma_2=1$~MeV, increasing $\sigma_1$ from 0.6 to 1.2~MeV moves the crossing from 1.179 to 1.265~MeV, compared with 1.176 and 1.261~MeV from Eq.~\eqref{crossing}. Scaling both widths together scales the predicted radius in the same proportion.

\begin{figure*}[t]
\graph{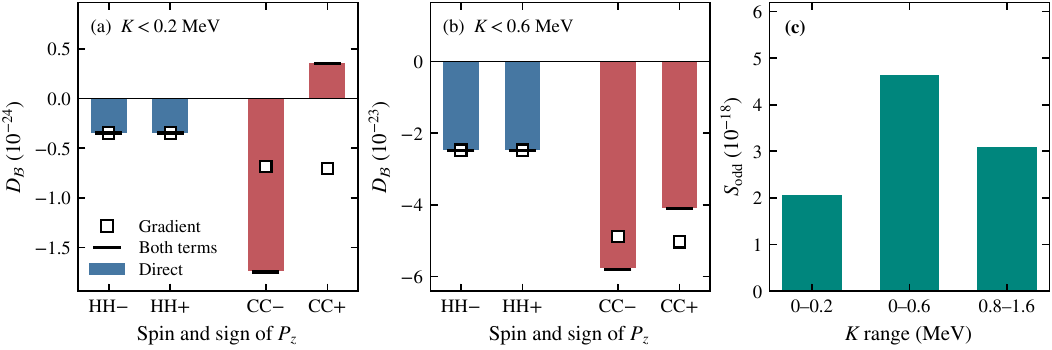}
\caption{Longitudinal momentum selection at $Eb_y=50$. The signs denote bins with $P_z<0$ and $P_z>0$ in the laboratory, $2<|P_z|<6$ MeV. Bars give the integrated weak difference. Squares and black ticks show the gradient contribution and the sum in Eq.~\eqref{unequal} for translation of beam 1. They coincide for HH. The recoil cut increases from 0.2 MeV in (a) to 0.6 MeV in (b). The vertical units differ by a factor of ten. (c) Counting sensitivity of the CC difference between bins, Eq.~\eqref{odd}, for the two disks and the annulus.}\label{long}
\end{figure*}

\subsection{Longitudinal momentum selection}

Unequal orbital modes can produce a forward--backward asymmetry of the scalar intensity in monochromatic collisions~\cite{Zhao}. Here each longitudinal bin already contains a difference of reflected rates. Reflection leaves $P_z$ unchanged. For CC the two oriented areas carry different weights when $P_z\ne0$. In the two joint preparations Eq.~\eqref{legs} takes the form
\begin{align}
 \frac{D_{\II}}{\Awr}&\simeq-\frac{T_{\II}}{4ac},\nonumber\\
 \frac{D_{\III}}{\Awr}&\simeq
 -\frac14\left(\frac1{ac}+\frac1{c^2}\right)T_{\III}
 +\frac12\left(\frac1{c^2}-\frac1{a^2}\right)V_{\III}.
 \label{unequal}
\end{align}
The coefficient multiplying $V_{\III}$ is odd in the measured laboratory momentum $P_z$. A cut on small recoil suppresses $T_i$ and enhances the relative importance of this term. At $K=0$ the incoming transverse momenta are antiparallel in each amplitude, so the HH determinant is real after removing the winding phase. The two values of $\vk$ in a cross term can still span a finite area, giving a CC response at unequal energies.

For a component $M=|M|\exp(\ii\varphi)$ of the amplitude, its contribution to $V$ is $\across{\nab |M|^2}{\nab\varphi}/2$ wherever the phase is regular. This bilinear depends on the phase gradient as well as the intensity. Its separation from $T$ requires a convention for translating the beams. In Eq.~\eqref{conv} beam 2 is fixed. Translating the two by $\bvec/2$ and $-\bvec/2$ instead multiplies the amplitude by $\exp(\ii\K\cdot\bvec/2)$. Then $V$ becomes $V-T/4$ and the coefficient of $T$ for CC becomes $-(1/a+1/c)^2/8$. The observed weak difference is invariant under this common translation.

For $K=0$ the amplitude in Eq.~\eqref{gauss} is proportional to $(b_x+\ii b_y)\exp(-\sigma_*^2 b^2/2)$ up to a constant factor. The two derivatives are in quadrature at the origin and $V$ is proportional to $(1-\sigma_*^2 b^2)\exp(-\sigma_*^2 b^2)$. At small offsets it is positive. In the beam-1 translation convention the phase contribution for positive $P_z$ then opposes the negative gradient contribution from the surrounding disk. For negative $P_z$ they reinforce each other.

With $Eb_y=50$ ($98.7$ fm) we select $K<0.2$ MeV, $|P^0-2E|<1$ MeV and $2<|P_z|<6$ MeV, keeping the same angular range as in A. For CC the positive and negative bins $\mathrm C_\pm$ each have $Q_{\B}=5.13\times10^{-13}$. In units of $10^{-25}$ the gradient terms are $-7.06$ and $-6.85$, respectively, and the phase contributions are $+10.63$ and $-10.63$. Direct integration at physical mass gives
\begin{equation}
 D_{\mathrm C_+,\III}=+3.56\times10^{-25},\qquad
 D_{\mathrm C_-,\III}=-1.74\times10^{-24}.
 \label{bins}
\end{equation}
The positive total in $\mathrm C_+$ has the opposite sign to the gradient prediction alone in this convention. The bin half-difference is $1.05\times10^{-24}$. For HH we find $-3.48\times10^{-25}$ in each bin to the precision shown. Combining the bins largely cancels the odd contribution when their bilinear weights agree. Enlarging the disk to $K<0.6$ MeV gives greater weight to the gradient and both CC totals become negative [Fig.~\ref{long}].

The sign contrast and the counting sensitivity favor different cuts. For disjoint bins measured using the same incident pairs, the variances of the two signed counts add in the rare-event limit. With equal exposure in the two mirror settings, the sensitivity per square root of the total number of pairs is
\begin{equation}
 S_{\rm odd}=\frac{|D_{\mathrm C_+}-D_{\mathrm C_-}|}
 {\sqrt{Q_{\mathrm C_+}+Q_{\mathrm C_-}}}.
 \label{odd}
\end{equation}
For CC this gives $2.07$, $4.64$ and $3.10$ in units of $10^{-18}$ for the 0.2 and 0.6~MeV disks and the $0.8$--$1.6$~MeV annulus, respectively. The larger disk collects eight times the signed contrast at only 3.6 times the counting noise. In the annulus the contrast increases by another factor of two, but the noise triples. The odd combination retains any difference in the gradient weights between the bins as well as the change of the phase term. Its interpretation in terms of the two contributions requires the same translation convention throughout.

Sensitivity to a spatial phase also occurs for coherent electron states without orbital winding~\cite{CoherentCat,Vortex36}. As a control we use two Gaussian spectra with a factor $\exp(\ii\zeta k_xk_y/E^2)$ on beam 1. The mean orbital projection and winding both vanish. At $P^0=2E$, $P_z/E=0.04$, $K=0$, $Eb_y=150$, $b_x=0$ and $\hat{\mathbf n}^*=\hat{\mathbf x}$, the massless CC result is $A/\Awr=\mp4.03\times10^{-7}$ for $\zeta=\pm10^4$ and zero for $\zeta=0$. This local response depends on the orientation of the phase pattern relative to the displacement. For the vortex the phase gradient circulates around the axis, so a full azimuthal acceptance retains a signal even for a centered collision.

\begin{figure*}[t]
\graph{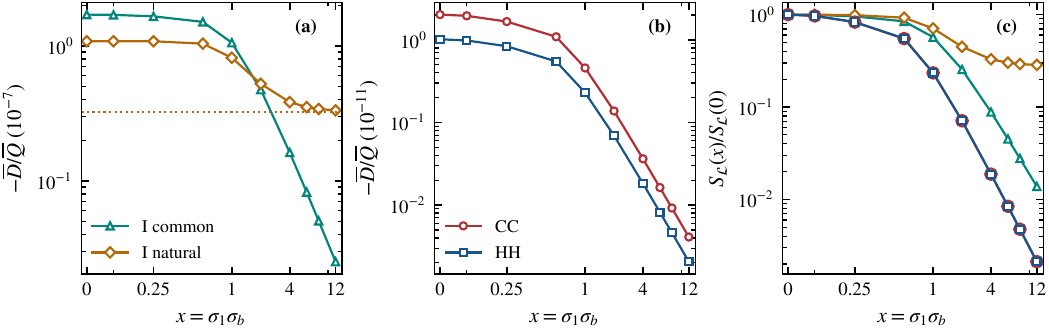}
\caption{Effect of centered, two-dimensional position fluctuations in A. (a,b) Magnitude of the negative asymmetry formed from separately averaged counts. The dotted line in (a) is the uniform-area limit for natural I. (c) Sensitivity at equal integrated luminosity relative to perfect centering for each state, using the same styles as in (a,b). The abscissa is linear near zero and logarithmic above $x=0.4$. Lines connect calculated points.}\label{jitter}
\end{figure*}
\section{Spatial averaging and statistical sensitivity}\label{spread}
Fluctuations of the beam centers mix collisions on opposite sides of the weak zero. For a centered Gaussian distribution of displacements with standard deviation $\sigma_b$ in each Cartesian component, averaging the probability multiplies the cross term between $\vk$ and $\vk'$ by
\begin{equation}
 \exp[-\sigma_b^2|\vk-\vk'|^2/2].
 \label{smear}
\end{equation}
This suppression of coherence reduces the signed numerator more rapidly than the accepted probability. At $x=\sigma_1\sigma_b=1$, corresponding to an uncertainty of 247 fm per component, the CC asymmetry in A changes from $-2.03\times10^{-11}$ to $\overline D_{\B}/\overline Q_{\B}=-4.58\times10^{-12}$ while the probability decreases by about $10\%$.

\begin{table*}[t]
\caption{Counting sensitivity in centered disk B with no jitter. $\LL$ is in $10^{-8}\ {\rm GeV}^2$ per incident pair, $\sigma_Q=Q_{\B}/\LL$ in $\mu{\rm b}$, and the ideal integrated luminosity $25/S_{\LL}^2$ in $\mathrm{ab}^{-1}$. R and RR use Gaussian beams of the same momentum widths with one or both beams fully right-handed in the plus arm and reversed in the minus arm.}\label{cost}
\begin{ruledtabular}
\begin{tabular}{lcccc}
Preparation & $\LL$ & $\sigma_Q$ & $S_N$ & Integrated luminosity for $5\sigma$\\
\hline
I common & 7.276 & 10.411 & $5.766\times10^{-12}$ & $1.405\times10^{2}$ \\
I natural & 7.689 & 9.347 & $3.654\times10^{-12}$ & $3.698\times10^{2}$ \\
HH & 4.848 & 7.665 & $3.145\times10^{-16}$ & $3.147\times10^{10}$ \\
CC & 4.848 & 7.665 & $6.257\times10^{-16}$ & $7.951\times10^{9}$ \\
R & 12.422 & 8.592 & $1.066\times10^{-11}$ & $7.024\times10^{1}$ \\
RR & 12.422 & 14.328 & $1.650\times10^{-11}$ & $2.928\times10^{1}$ \\

\end{tabular}
\end{ruledtabular}
\end{table*}
A uniform integral over the displacement plane gives $(2\pi)^2\delta^2(\vk-\vk')$. Once the transverse momenta coincide, energy and longitudinal momentum conservation fix the same incoming longitudinal momenta on the opposite half spaces. The resulting rate depends only on the momentum-diagonal spin distributions. The loss of orbital phase information under averaging over target position also occurs in scattering of twisted electrons from macroscopic targets~\cite{SerboMott,KarlAtom,Atomic}. Here the area integral of $D_{\B}$ vanishes for all four H and C combinations and for common I. For natural I the area-integrated ratio in A is $-3.26\times10^{-8}$ [Fig.~\ref{jitter}(a)]. The accepted momenta favor one helicity through its radial spectrum, an effect that survives complete momentum dephasing.

If the signed integral vanishes and the second moment exists, expanding the position distribution for large $\sigma_b$ gives
\begin{equation}
 \frac{\overline D_{\B}}{\overline Q_{\B}}\simeq
 -\frac{\int \dd^2b\,b^2D_{\B}(\bvec)}
 {2\sigma_b^2\int\dd^2b\,Q_{\B}(\bvec)}.
 \label{tail}
\end{equation}
For the scalar overlap in Eq.~\eqref{gauss} the drop in the weak difference can be calculated at fixed recoil radius. Choose $\K$ along $x$ and average over the orientation of $\bvec$. The terms linear in $b_y$ vanish and $\langle b_y^2\rangle=b^2/2$. Substitution in Eq.~\eqref{tv} gives, to leading order,
\begin{equation}
 \langle (T,V)\rangle_{\phi_b}
 =(1-t_b)e^{-t_b}(T,V)_{b=0},\quad t_b=\sigma_*^2 b^2 .
 \label{azavg}
\end{equation}
Thus the displacement zero for an azimuthally complete acceptance comes from a common spatial factor. The HC recoil zero comes from the relative weights of $T$ and $V$ at the center. The third reversal, in the longitudinal bins of Fig.~\ref{long}, occurs because unequal energies change the coefficient of $V$ itself. For a centered Gaussian distribution the average of $(1-t_b)e^{-t_b}$ is $(1+2\sigma_*^2\sigma_b^2)^{-2}$, independent of the recoil cut. At $x=0.4$ we obtain a factor of 0.700 for the HC difference in the 0.8~MeV disk and find the crossing still at 1.209~MeV in the full calculation. The electromagnetic rate has a different profile [Eq.~\eqref{profile}]. Position fluctuations fill the low-recoil region and reduce the asymmetry in this disk to $6.18\times10^{-12}$.

At large $\sigma_b$ the weak difference of these smooth modes falls as $\sigma_b^{-4}$ in the factorized approximation, whereas $\overline Q_{\B}$ falls as $\sigma_b^{-2}$. For common I the winding $-1$ branch of beam 2 has nonzero limiting radial modulus at the origin of momentum space. The azimuthal singularity produces a $b^{-2}$ amplitude tail, so the second moment can depend logarithmically on the outer radius. The approach to the diagonal limit in this control is sensitive to the radial profile near the axis.

For $N$ incident pairs divided equally between reflected settings, independent rare counts with unit efficiency give a significance $\sqrt N\,S_N$. The sensitivities per square root of incident pair number and integrated luminosity are
\begin{equation}
 S_N=\frac{|\overline D_{\B}|}{\sqrt{\overline Q_{\B}}},\qquad
 S_{\LL}=\frac{S_N}{\sqrt{\overline{\LL}}}.
 \label{stat}
\end{equation}
Here $\overline{\LL}$ is the integrated luminosity per incident pair. At equal total integrated luminosity the significance is $\sqrt{N\overline{\LL}}\,S_{\LL}$. For counterpropagating paraxial beams we use the normalized transverse overlap~\cite{L35,L17},
\begin{equation}
 \LL(\bvec)=\int\dd^2r\,\rho_1(\mathbf r-\bvec)\rho_2(\mathbf r),
 \quad \int\dd^2r\,\rho_a(\mathbf r)=1 .
 \label{lum}
\end{equation}
The transverse densities in Eq.~\eqref{lum} are averaged over spin branches. Applying the same displacement distribution to the overlap and the two counts gives $2\pi\sigma_b^2\overline{\LL}\to1$ for broad jitter. In CC at $x=12$ this product is already 0.991 while the asymmetry has fallen to $-4.10\times10^{-14}$. Correcting for the luminosity loss leaves the cancellation of weak differences from different offsets intact. Normalizing each curve to perfect centering removes the leading factor of two between HH and CC in Fig.~\ref{jitter}(c).

The polarized controls in Table~\ref{cost} use fundamental Gaussian modes. Even common I requires about twice the luminosity of the single polarized control in disk B. For HH and CC the suppression of the asymmetry by two powers of the opening angle enters quadratically in the required luminosity. CC would require about $8\times10^9\ {\rm ab}^{-1}$ under the ideal counting assumptions. The narrow longitudinal bins further reduce the yield.

Correlations of beam position and angle with the reversed setting are a known source of systematic errors in polarized electron experiments~\cite{Humensky,L161}. For the present comparison a shift $\delta b$ of the reflected setting alone gives $D_{\rm em}=[Q_{\B}(b)-Q_{\B}(b+\delta b)]/2$. At $b=0$ in A, a mismatch $\sigma_1\delta b=10^{-4}$ gives $-1.10\times10^{-18}$ for CC, about 122 times the magnitude of the weak difference. This background is quadratic at the center and linear wherever the profile has a nonzero slope. For an even accepted rate profile, opposite offsets $\pm\delta b/2$ about the center give exactly the same electromagnetic probability. With a common bias $b_c$ the offsets $b_c\mp\delta b/2$ instead give $D_{\rm em}\simeq-\delta b\,Q_{\B}^\prime(b_c)/2$. This cancellation at zero bias requires a symmetric acceptance. An efficiency half-asymmetry of $2\times10^{-12}$ or a residual longitudinal polarization of order $10^{-5}$ with an analyzer of order $2\times10^{-7}$ would contribute about ten percent of the centered signal.

\section{Conclusions}
The spin sum in M{\o}ller scattering retains information about the preparation of the incoming electrons when several momentum pairs feed the same final state. In the two equal-chirality channels the spinor overlaps have opposite imaginary parts. A relative orbital phase converts them into different real interference weights for left and right chirality. The weak neutral current resolves this difference in the coincidence rate without a final spin measurement. Momentum dephasing removes the effect if the spin populations are equal at each momentum. Equal integrated helicity populations alone allow a residual signal, as the helicity-dependent radial spectra of natural I illustrate.

The comparison between helicity and canonical spin preparations holds both the momentum distributions and the populations of $J_z$ fixed. The Gaussian packet with zero winding plays two roles. Its angular spread sets the range of momenta that interfere with the vortex, and its spin rotation contributes to the weak rate at the same order in the opening angle as that of the vortex. The winding on the first packet allows the resulting signal to survive azimuthal integration. Removing the winding while retaining the radial spectrum leaves a geometric response when the displacement and the selected recoil define a handed configuration.

For like spin preparations at balanced energies, the weak difference can be predicted to leading paraxial order from an electromagnetic displacement scan given the preparation and the plane-wave weak analyzer. The prediction uses the circulation of a recoil moment normalized per incident pair. In the annulus studied here this circulation is stationary at 316~fm, whereas the probability peaks at 211~fm. Collisions on opposite sides of the stationary point contribute with opposite signs. Averaging over beam positions therefore reduces the sensitivity even after accounting for the loss of luminosity. The very small asymmetries and the sensitivity to relative alignment make polarized beams substantially more efficient for measuring the weak charge.

Longitudinal and transverse recoil cuts probe different aspects of the two spin rotations. In CC the phase terms from the two spin rotations cancel at equal energies. A longitudinal momentum cut lifts this cancellation and gives opposite weak signs in the two small-recoil bins. For mixed preparations the phase term survives at equal energies. Canonical spin on the Gaussian beam gives opposite signs on inner and outer recoil rings, with a zero of the integrated difference at 1.209~MeV for the specified packets. With canonical spin on the vortex the two contributions reinforce each other. These two preparations have nearly identical electromagnetic yields. The dependence of the weak count on the recoil cut distinguishes which electron carries the canonical spin across its momentum distribution.

\par\medskip\noindent\textit{Disclosure.}\enspace
AI tools assisted with theoretical derivations, numerical calculations and checks, literature review, figure preparation, and manuscript writing.\par

\appendix
\section{Chiral overlaps and mass corrections}\label{spinapp}
For a canonical column $w$, the Weyl components of a positive-energy spinor are
\begin{equation}
 u_\eta(p)=\frac{E_p+m_e+\eta\sg\cdot\vp}{\sqrt{2(E_p+m_e)}}w .
\end{equation}
Contraction of the two equal-chirality Pauli currents gives Eq.~\eqref{det} by antisymmetry of their two spin indices. For massless plane waves the electromagnetic spin sums with specified equal helicities give $4e^4/[y^2(1-y)^2]$. Opposite helicities give this result times $y^4+(1-y)^4$. In the former channels the amplitude ratio from Eq.~\eqref{graphs} is $2\sqrt{2}G_F s\,y(1-y)g_\eta^2/e^2$. Taking the interference and averaging over the second beam yields Eq.~\eqref{pw}, since $g_L^2-g_R^2=1-4\sin^2\theta_W$.

For HH let $C=\cos(\thetak/2)$ and $S=\sin(\thetak/2)$. After extraction of the winding phase the right-handed determinant at the upper root is $C^2-S^2 e^{2\ii\delta}$. The lower root gives its complex conjugate. The negative imaginary part of the square of the upper-root determinant divided by $1-X^2$ yields $G_{\II}$. In I the determinant has the additional factor $e^{-\ii\delta}$. For CC we sum the canonical columns with the projectors $\Pi_\eta(\hat{\mathbf n})=(1+\eta\sg\cdot\hat{\mathbf n})/2$. Antisymmetry of the determinant and $\sigma_y\Pi_\eta^T\sigma_y=\Pi_{-\eta}$ give the overlap
\begin{equation}
 H_\eta=\operatorname{tr}[
 \Pi_\eta(1')\Pi_{-\eta}(2')\Pi_{-\eta}(2)\Pi_\eta(1)] ,
 \label{trace}
\end{equation}
with arguments denoting the unit momentum directions. For four signed axes $\mathbf v_j$ in trace order the imaginary part is $\sum_{j<k<l}\mathbf v_j\cdot(\mathbf v_k\times\mathbf v_l)/8$. Substitution gives $-\eta\,2XYZ$ and the diagonal overlap $1-X^2$, yielding $G_{\III}$.

For continuous momenta the compensated right-handed columns near the two axes are proportional to $(1,k_+/(2a))^T$ and $((\K-\vk)_-/(2c),1)^T$ to the required order. Their determinant contains the complex correction $-k_+(\K-\vk)_-/(4ac)$. With $\boldsymbol\Delta=\vk-\vk'$ this gives $g_{\II}=\across{\K}{\boldsymbol\Delta}/(4ac)$. For a canonical mixture on a given leg, summing over the fixed spin label inserts the inner product of its compensated helicity columns at $p$ and $p'$ in the chiral amplitude product. On beam 1 the imaginary part for right chirality is $\across{\vk}{\vk'}/(4a^2)$. On beam 2 it is $-\across{(\K-\vk)}{(\K-\vk')}/(4c^2)$. Left chirality complex conjugates the two results. In the convention $1-\ii\eta g_i$ the increments are therefore
\begin{align}
 \delta g_1&=-\frac{\across{\vk}{\vk'}}{4a^2},\nonumber\\
 \delta g_2&=\frac{\across{\K}{\boldsymbol\Delta}+\across{\vk}{\vk'}}{4c^2}.
 \label{area}
\end{align}
In the paired momentum integral $\ii\boldsymbol\Delta$ gives $-\nab Q$ and $\ii\across{\vk}{\vk'}$ gives $2V$ by antisymmetrizing the two displacement derivatives. Adding the increments for the selected legs proves Eq.~\eqref{legs}. For opening angles of order $\epsilon$ the next terms in the spinor phase are of order $\epsilon^4$. Variation of the hard factors can give corrections of order $\epsilon^3$ in $D/(Q\Awr)$ for oblique exits away from nodes. The linear variation cancels for symmetric transverse emission at balanced energies.

A fixed helicity column has a suppressed Weyl component of relative size $m_e/(E_p+|\vp|)$. With fixed incoming helicities and outgoing spins summed, a single chirality flip cannot interfere with the massless channel. In CC the canonical average couples unlike helicities across incident directions and a single suppressed component can contribute. For example, define $c_D=\partial_{(m_e/E)}\ln |D|$ at zero mass with angles and energy fixed. For $\delta=30^\circ$, $\hat{\mathbf n}^*=(1,1,1)/\sqrt3$ and zero offset we obtain $c_D=-1.00005$ at 50 mrad and $-1.00542$ at $\thetak=30^\circ$ for CC. The corresponding slopes of $\ln Q$ are $0.000034$ and $0.00681$. A common mass correction to all normalized asymmetries would therefore be inappropriate.

A useful test when the leading HH term vanishes is $K=0$, $P^0=2E$, $P_z/E=0.04$, $Eb_y=50$, $b_x=0$ and $\hat{\mathbf n}^*=(1,0,1)/\sqrt{2}$. For HH, $A/\Awr$ changes from zero at zero mass to $-2.17\times10^{-9}$ at physical mass. For CC the phase response is already present at zero mass and the ratio increases from $1.321\times10^{-5}$ to $1.356\times10^{-5}$. Varying the mass between $m_e/4$ and $2m_e$ gives quadratic and linear leading shifts, respectively, for this geometry.

\section{Phase space and numerical checks}\label{numerics}
The cutoff in Eq.~\eqref{packet} restricts $\xi_a p_z$ to the incident half space. In each of the radial and longitudinal deviations in width units it is unity through seven widths and falls smoothly to zero at eight. This keeps all components away from the photon poles in the hard angular windows. A convenient reduction of Eq.~\eqref{conv} uses a longitudinal boost to $P_z'=0$. Let $H=\sqrt{(P^0)^2-P_z^2}$ and $m_{1T}^2=m_e^2+k^2$, $m_{2T}^2=m_e^2+|\K-\vk|^2$. Then
\begin{align}
 E_1'&=(H^2+m_{1T}^2-m_{2T}^2)/(2H),\nonumber\\
 k_z'&=\sqrt{(E_1')^2-m_{1T}^2},\qquad
 \dd\nu_P=\frac{\dd^2 k}{16\pi^2 H k_z'} .
\end{align}
We keep the real positive root satisfying the incident supports upon boosting back. Equivalently $Hk_z'=|E_2p_{1z}-E_1p_{2z}|$ is the Jacobian in the laboratory reduction. For the outgoing pair we use $|\vp_3^*|=\sqrt{s}\beta/2$ and boost both momenta back before evaluating the currents. This procedure keeps a single final basis for all incoming alternatives.

We evaluate the parity-odd interference directly. The transverse integration uses finite-interval Gauss--Legendre quadrature with polar subdivisions at the azimuthal core for common I. Reversing the outgoing labels, rephasing the spinors together with their coefficients, and reflecting oblique exits test the exchange and spin conventions. For the two roots $|Q_+-Q_-|/(2Q)$ stays below $4\times10^{-16}$.

For the four H and C combinations in Table~\ref{rates} we also evaluate Weyl contractions in polar coordinates about $\vk=\lambda\K$. We use Gauss--Laguerre quadrature in $|\vk-\lambda\K|^2/(2\sigma_*^2)$ and a periodic azimuthal sum. Raising the radial and azimuthal orders from $(6,14)$ to $(8,18)$ together with the final momentum orders changes all eight weak differences by less than $4\times10^{-7}$ fractionally. The table uses the higher orders. The finite-interval calculation for HH and CC agrees within $0.01\%$. As a check on the expansion, reducing all packet widths and momentum cuts relative to the reference four-momentum $(2E,\boldsymbol{0})$ to 0.35 of their original values at zero mass gives the ratios $(1,0.90395,2.09605,1.99999)$ for A, in the order of Eq.~\eqref{mixed}.

In Fig.~\ref{disk} we integrate the Legendre interpolants of $\dd Q/\dd K^2$ and $\dd D/\dd K^2$ over each disk. Increasing the radial order from 12 to 18 and refining the other integrals shifts the zero of $D$ by less than $10^{-6}$~MeV. At $1$~keV below and above this zero, $D$ is $+5.56\times10^{-24}$ and $-5.57\times10^{-24}$, respectively. Dirac currents with Cartesian Gauss--Hermite integration and one representative per outgoing pair reproduce the quoted zero.

For matched radial spectra the factors $|\vk|$ and $|\K-\vk|$ can be nonsmooth at their respective origins. For $K>0$ we align $x$ with the recoil and put $k_x+\ii k_y=K[1+\cosh(\mu+\ii\psi)]/2$ with $\mu\geq0$ and $0\leq\psi<2\pi$. The two radii are $K(\cosh\mu\pm\cos\psi)/2$ and their product is the Jacobian. Increasing the orders in $(\mu,\psi)$ from $(24,40)$ to $(36,64)$ changes the two winding ratios by less than $4\times10^{-11}$ in absolute value. For the displaced packet without winding the box asymmetry changes by less than $3\times10^{-17}$ on increasing these orders from $(18,32)$ to $(26,48)$ and refining the final integrals.

Across seven benchmark comparisons of integrated rates, differences and asymmetries the two implementations agree within $0.07\%$. For the smaller positive numerator in Eq.~\eqref{bins}, increasing the numbers of nodes in $(P^0,P_z,K,\phi_K,\cos\theta^*,\phi^*)$ from $(4,4,4,8,6,12)$ to $(6,6,5,10,8,16)$ and the transverse order from 24 to 28 changes $D$ from $3.596$ to $3.559$ in units of $10^{-25}$. An independent integration gives the same sign. The zero of Fig.~\ref{zero} is tested by bracketing in displacement. Changing the step of the electromagnetic derivative from 0.020 to 0.005 changes its central CC prediction by $0.023\%$.

For Eq.~\eqref{lum} we Fourier transform the normalized transverse envelopes with their leading harmonics and average their squared moduli. With $\widetilde\rho_a$ the density transforms and a mean offset $\bvec_0$, the overlap is
\begin{equation}
 \overline{\LL}=\int\frac{\dd^2q}{(2\pi)^2}
 e^{\ii\mathbf q\cdot\bvec_0-\sigma_b^2q^2/2}
 \widetilde\rho_1^*(\mathbf q)\widetilde\rho_2(\mathbf q).
\end{equation}
A paraxial Gaussian has density $\rho_{a,0}=(\sigma_a^2/\pi)\exp(-\sigma_a^2 r^2)$. For the matched unit vortex of HH or CC the density of beam 1 acquires the factor $\sigma_1^2 r^2$. Completing the square in the overlap puts the product of Gaussians at $\mathbf r=\lambda\bvec$. The mean squared distance from the vortex axis is then $1/(\sigma_1^2+\sigma_2^2)+(1-\lambda)^2b^2$. Thus for $t_b=\sigma_*^2b^2$,
\begin{align}
 \LL_{00}(b)&=\frac{\sigma_*^2}{\pi}e^{-t_b},\nonumber\\
 \LL_{10}(b)&=\LL_{00}(b)\,[\lambda+(1-\lambda)t_b].
\end{align}
Both integrate to unity over the displacement plane. At zero mean displacement the Gaussian average gives
\begin{equation}
 \overline{\LL}_{10}=\frac{\sigma_*^2}{\pi}
 \frac{\lambda+d}{(1+d)^2},\qquad d=2\sigma_*^2\sigma_b^2 .
\end{equation}
These expressions neglect the remote taper. In I each pair of harmonics requires its own overlap before averaging, since different windings give distinct spatial densities even for a common radial spectrum.

For the spatial averages we use 12 azimuths and integrate to $\sigma_1 b=8.5$ for smooth profiles and 22 for common I. Refinement to 24 azimuths and a cutoff of 28 puts the uncertainty in the common-I asymmetry at $x=12$ ($-2.52\times10^{-9}$) at about $0.4\%$. For HH and CC the momentum-space calculation using Eq.~\eqref{smear} agrees within $0.01\%$ at $x=0,1,4,12$.

\bibliography{refs}
\end{document}